\let\UDMKernelLabel\label
\documentclass[aps,prd,10pt,twocolumn,superscriptaddress,nofootinbib,floatfix,longbibliography]{revtex4-2}
\usepackage[T1]{fontenc}
\usepackage{lmodern}
\usepackage{amsmath,amssymb,mathtools}
\usepackage{graphicx,booktabs}
\usepackage{array}[=2016-10-06]
\usepackage{xcolor}
\makeatletter
\@ifl@t@r\fmtversion{2023-06-01}{%
  \let\label\UDMKernelLabel
  \let\ltx@label\UDMKernelLabel
}{}
\makeatother
\usepackage[colorlinks=true,linkcolor=blue!55!black,citecolor=green!40!black,urlcolor=blue!55!black]{hyperref}
\newcommand{\Lag}{\mathcal L}
\newcommand{\dd}{\mathrm d}
\newcommand{\cs}{c_s}
\newcommand{\fg}{f_{\mathrm g}}
\newcommand{\rhok}{\rho_{\mathrm{kin}}}
\newcommand{\rhoe}{\rho_{\mathrm{ext}}}
\newcommand{\pe}{p_{\mathrm{ext}}}
\newcommand{\keff}{k_{\mathrm{eff}}}
\newcommand{\sref}{\sigma_{8,\mathrm{ref}}}
\newcommand{\zref}{z_{\mathrm{ref}}}
\newcommand{\cJ}{c_J}
\newcommand{\hMpc}{h\,\mathrm{Mpc}^{-1}}
\newcolumntype{L}[1]{>{\raggedright\arraybackslash}p{#1}}
\begin{document}
\title{Reconstructing a Born--Infeld scalar for unified dark matter and dark energy}
\author{Ioannis Pantos}
\author{Leandros Perivolaropoulos}
\affiliation{Department of Physics, University of Ioannina, GR-45110 Ioannina, Greece}
\author{Shashank Shekhar Pandey}
\affiliation{Department of Astrophysics \& High Energy Physics, S.~N.~Bose National Centre for Basic Sciences, Block JD, Sector III, Salt Lake, Kolkata 700106, India}
\date{\today}
\begin{abstract}
A unified dark sector must provide negative background pressure while
allowing density perturbations to grow. We study the Born--Infeld scalar
$\Lag=-f(\phi)\sqrt{1-2X/\alpha}-V(\phi)$, whose rest-frame sound speed
obeys $\cs^2=1-2X/\alpha$. This linear relation is a simple criterion
that selects the square-root kinetic term. For $\cs\ll1$, that term
behaves approximately as pressureless matter, while the potential
supplies the negative pressure. We give the reconstruction of $f$ and
$V$ from physically admissible expansion and sound-speed histories,
including separately conserved fluids, and apply it to late-time
distance and growth data. We consider a constant sound speed with a
flexible expansion history and the minimal model with constant $f$ and
$V$, for which $\cs\propto a^3$ when $\cs^2\ll1$. The nominal 95\%
profile-likelihood bounds are $\cs^2<7.8\times10^{-7}$ and
$\cs^2(z=0)<4.5\times10^{-6}$ when galaxy velocities are identified
with the scalar flow. If galaxies instead follow a separately evolved
pressureless component with the adopted baryon share, the bounds
weaken to $8.8\times10^{-6}$ and $8.0\times10^{-4}$. The one-fluid
reconstruction is compatible, in pointwise 95\% bands, with the
functions producing a $\Lambda$CDM expansion. The data require no detectable sound speed, and no fitted model is
preferred over $\Lambda$CDM once its additional parameters are
counted. The comparison quantifies
how the inferred pressure bounds depend on the velocity traced by
galaxies, while the reconstruction connects those bounds to the
underlying field functions. These data do not distinguish Born--Infeld
dynamics from other unified models.
\end{abstract}
\maketitle
\raggedbottom

\section{Introduction}
\label{sec:introduction}

In $\Lambda$CDM, cold dark matter forms structure and a cosmological
constant drives accelerated expansion. Unified dark matter (UDM)
models ask whether a single field can perform both
roles~\cite{Kamenshchik2001,Bilic2002,Scherrer2004,Bertacca2010}.
The requirements concern different properties of its pressure.
Acceleration needs a sufficiently negative background equation of
state, $w=p/\rho<-1/3$ for the total cosmic fluid. Clustering needs
small pressure perturbations in the rest frame of the clustering
component, described by its sound speed $\cs$.

The physical reason for the second requirement is simple. In an
overdense region, a pressure gradient opposes gravitational infall.
If a sound wave crosses the region faster than the expansion time
$H^{-1}$, pressure can prevent its growth. For a perturbation of
comoving wavenumber $k$, this gives the approximate condition
\begin{equation}
 \cs k\lesssim aH .
 \label{eq:jeans-rule}
\end{equation}
At $k=0.2\,\hMpc$ today, $aH/k\simeq1.7\times10^{-3}$ in units of the
speed of light. Thus a unified field must combine negative background
pressure with a sound speed far below unity. Reproducing the expansion
history alone is insufficient.

A nonoscillating canonical scalar has $\cs=1$ for any potential.
Noncanonical scalars, or k-essence, can instead have small sound
speeds~\cite{GarrigaMukhanov1999,Scherrer2004}. Earlier work developed
UDM models with independent functions controlling the background and
perturbations, including reconstruction from a prescribed expansion
and sound-speed history
\cite{BertaccaMatarresePietroni2007,Bertacca2008b,Bertacca2010}.
Here we use the Born--Infeld form. It follows if the squared sound
speed decreases linearly with the kinetic variable $X$, from unity at
$X=0$ to zero at a finite value of $X$. This relation defines the simplicity criterion used here.
The square-root term of this Lagrangian behaves as cold matter when
the sound speed is small, like the tachyon matter of string theory~\cite{Sen2002b}, while
a separate potential supplies the negative pressure that drives the
acceleration (Sec.~\ref{sec:model}).

We connect this physical picture to late-time observations through
reconstruction and growth constraints. We first explain
why a potential separates the negative background pressure from the
sound speed, and derive the map from $H(z)$ and $\cs(z)$ to the two
field functions. We then fit DESI BAO, Union3 supernovae and 17 growth
measurements. Two cases are central: a constant sound speed with a
flexible expansion history, and constant field functions, which give a
minimal model with one parameter beyond $\Lambda$CDM. The underlying
reconstruction and the minimal model are established
ideas~\cite{Bertacca2008b,ChimentoLazkozSendra2010}; the present analysis
combines their interpretation with the specified data and examines how
the inferred limits depend on the velocity traced by galaxies.

That last distinction is essential. Redshift-space distortions measure
galaxy velocities. The pressure gradient of the scalar acts directly
on its own energy flow, whereas a pressureless component responds only
to the gravitational potential. The main posterior analysis and
reconstructed bands use a one-fluid description, identifying galaxy
velocities with the scalar flow. We also give profiles with a separate
pressureless component, a more physically motivated description of
galaxy motion. In these additional profile fits the remaining
parameters are reoptimized at each sound speed. They quantify the
change in the limits; the posterior bands presented here remain those
of the one-fluid analysis.

We assume general relativity, spatial flatness, metric signature
$(-,+,+,+)$ and units $8\pi G=c=1$, except where $c$ is restored in
distances. An overdot denotes cosmic time, $N=\ln a$, and
$h=H_0/(100\,\mathrm{km\,s^{-1}\,Mpc^{-1}})$.

\section{The scalar model and its physical interpretation}
\label{sec:model}

\subsection{From the sound speed to the Lagrangian}
\label{subsec:theory}

For a scalar with only first derivatives in its Lagrangian, define
$X=-g^{\mu\nu}\partial_\mu\phi\,\partial_\nu\phi/2$, so that
$X=\dot\phi^2/2$ on a homogeneous background. When its gradient is
timelike, $\Lag(X,\phi)$ has the stress tensor of a perfect fluid with
four-velocity $u_\mu=-\partial_\mu\phi/\sqrt{2X}$. Its density,
pressure and rest-frame sound speed are
\begin{equation}
 \begin{aligned}
 \rho_\phi&=2X\Lag_{,X}-\Lag,\qquad p_\phi=\Lag,\\
 \cs^2&=\frac{\Lag_{,X}}{\Lag_{,X}+2X\Lag_{,XX}} .
 \end{aligned}
 \label{eq:fluid}
\end{equation}
The sound speed compares changes in pressure and density at fixed
$\phi$. It is generally different from $\dot p_\phi/\dot\rho_\phi$,
which also includes the evolution of the background field. For
$\Lag=X-V$, Eq.~\eqref{eq:fluid} gives $\cs^2=1$: changing $X$ changes
the pressure and density by the same amount. Rapidly oscillating
canonical fields can behave as matter after averaging; that mechanism
is outside the nonoscillating class considered here.

An analytic Lagrangian with a positive term linear in $X$ approaches
this canonical behavior at small $X$. A simple way to move toward a
cold regime is to require
\begin{equation}
 \cs^2=1-\frac{2X}{\alpha},\qquad \alpha>0 .
 \label{eq:sound}
\end{equation}
Substituting this relation into Eq.~\eqref{eq:fluid} gives
$\partial_X\ln\Lag_{,X}=1/(\alpha-2X)$. Two integrations with respect
to $X$ then yield
\begin{equation}
 \boxed{\Lag=-f(\phi)\sqrt{1-2X/\alpha}-V(\phi).}
 \label{eq:lagrangian}
\end{equation}
The two functions are integration constants with respect to $X$.
This is the Born--Infeld form
\cite{BornInfeld1934,Bertacca2008b,MukohyamaNambaWatanabe2016}.
A positive field-dependent $\alpha$ can be made constant by a field
redefinition. Besides being the simplest choice, Eq.~\eqref{eq:sound}
singles out this form in a second way. Among Lagrangians $\Lag(X)$
with a finite sound speed, other than the canonical one, it is the only one under which simple
waves, disturbances that depend on one spatial coordinate and travel
in one direction, do not form caustics in flat
spacetime~\cite{DeserMcCarthySarioglu1999,MukohyamaNambaWatanabe2016,deRhamMotohashi2017}.
Other choices of sound-speed dependence can also produce viable
small-sound-speed models.

The analogy with a relativistic particle makes the mechanism
transparent. Define
\begin{equation}
 \gamma=\frac{1}{\sqrt{1-\dot\phi^2/\alpha}}=\frac1{\cs}.
 \label{eq:gamma}
\end{equation}
Here $\dot\phi$ is the rate of change of the field with cosmic time, not a galaxy velocity. The density
and pressure are
\begin{equation}
 \begin{aligned}
 \rho_\phi&=f\gamma+V=\frac f{\cs}+V,\\
 p_\phi&=-\frac f\gamma-V=-f\cs-V,\\
 \rho_\phi+p_\phi&=\frac{f(1-\cs^2)}{\cs}.
 \end{aligned}
 \label{eq:fluid-bi}
\end{equation}
Writing $\rhok=f/\cs$ for the entire square-root contribution, its
pressure-to-density ratio is $-\cs^2$. At $\gamma\gg1$ this
contribution is approximately pressureless and has a small sound
speed. The potential contributes density $V$ and pressure $-V$,
allowing acceleration independently of that small ratio. The
decomposition is useful physically, but its two parts need not be
separately conserved.

We work on the regular branch $f>0$, $0<\cs<1$. On this branch,
\begin{equation}
 \Lag_{,X}=\frac{f}{\alpha\cs}>0,\qquad
 \rho_{\phi,X}=\frac{f}{\alpha\cs^3}>0 .
 \label{eq:stability}
\end{equation}
The first inequality makes the gradient energy of linear fluctuations
positive, so there is no gradient instability; the second makes their
kinetic energy positive, so the scalar is not a ghost. Their ratio is
$\cs^2$. Section~\ref{subsec:scope} discusses the nonlinear regime
and the zero-sound-speed limit.

\subsection{Chaplygin gas, the minimal model and free functions}
\label{subsec:models}

\begin{figure*}[t]
 \centering
 \includegraphics[width=0.58\textwidth]{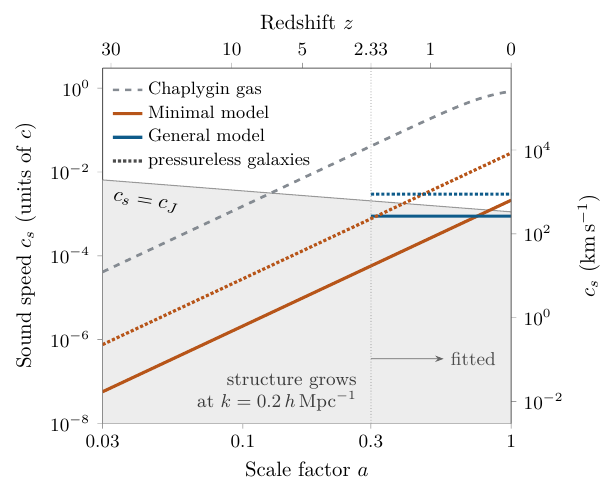}
 \caption{Sound-speed histories. Gray dashed: Chaplygin gas with
 $w_\phi=-0.7$ today. Orange: constant $f$ and $V$, with
 $\cs\propto a^3$ in the cold regime. Blue: constant sound speed over
 the fitted range $z\leq2.33$; its earlier history is unspecified.
 Solid and dotted curves use the nominal 95\% limits for scalar-flow
 and pressureless-galaxy velocities, respectively
 (Table~\ref{tab:results}). The shaded region has
 $\cs<\cJ$ at $k=0.2\,\hMpc$, using a $\Lambda$CDM background with
 $\Omega_m=0.3$ and the threshold of Eq.~\eqref{eq:jeans}.
 This instantaneous threshold is not itself an observational limit.}
 \label{fig:rungs}
\end{figure*}

Energy conservation, $\rho_{\phi,N}=-3(\rho_\phi+p_\phi)$, gives
\begin{align}
 \rhok{}_{,N}+3\rhok(1-\cs^2)&=-V_{,N}, \label{eq:exchange}\\
 \frac{\dd\ln\cs}{\dd N}
 &=3(1-\cs^2)+\frac{\dd\ln f}{\dd N}
   +\frac{\cs}{f}V_{,N}. \label{eq:flow}
\end{align}
Expansion dilutes $\rhok$ and therefore raises $\cs=f/\rhok$ if
$f$ is fixed. A decreasing prefactor, or energy transferred from the
potential, can counteract that rise. Figure~\ref{fig:rungs}
illustrates three cases.

For constant $f$ and $V=0$, $p_\phi=-f^2/\rho_\phi$: this is the
Chaplygin gas~\cite{Kamenshchik2001,Bilic2002}. Its equation of state
obeys $w_\phi=-\cs^2$. Acceleration in a scalar-dominated universe
therefore needs $\cs^2>1/3$, incompatible with clustering on galaxy
survey scales~\cite{Sandvik2004}. The same term cannot supply both
the required late-time negative pressure and a small sound speed.

Adding a constant positive $V$ removes this conflict. With constant
$f$ and $V$, Eq.~\eqref{eq:flow} integrates exactly to
\begin{equation}
 \begin{aligned}
 \rhok&=\sqrt{f^2+\rho_d^2},\qquad \rho_d=\rho_{d0}a^{-3},\\
 \frac{\cs^2}{1-\cs^2}&=\frac{f^2}{\rho_d^2}\propto a^6 .
 \end{aligned}
 \label{eq:minimal}
\end{equation}
For a universe containing only the scalar,
$3H^2=\sqrt{f^2+\rho_d^2}+V$. When $\rho_d\gg f$, this is the
$\Lambda$CDM expansion up to a relative correction $\cs^2/2$ to the
matter-like density, and
\begin{equation}
 \cs\propto a^3\qquad(\cs^2\ll1).
 \label{eq:a3}
\end{equation}
The field was colder in the past. The constants $\rho_{d0}$ and $V$
play the roles of matter density and vacuum energy, while $f$, or the
sound speed today, is one extra parameter
\cite{ChimentoLazkozSendra2010}. A constant potential supplies the negative background pressure.

If $f$ is constant but $V$ varies, the departure from the minimal
scaling has a precise measure:
\begin{equation}
 \begin{aligned}
 \frac{\dd}{\dd N}\ln\frac{\cs^2}{1-\cs^2}
   &=6(1+\mathcal B_V),\\
 \mathcal B_V&=\frac{V_{,N}}{3\rhok(1-\cs^2)} .
 \end{aligned}
 \label{eq:slow-potential}
\end{equation}
If $|\mathcal B_V|\leq\epsilon<1$ over an interval, the sound speed
increases there, with the logarithmic slope in the first line between
$6(1-\epsilon)$ and $6(1+\epsilon)$. Thus ``slowly varying'' means
small energy transfer compared with dilution, throughout the interval.

Allowing both $f(\phi)$ and $V(\phi)$ to vary gives the freedom to
choose the expansion and sound-speed histories independently, subject
to the conditions below. For example, $f\propto a^{-3}$ with nearly
constant $V$ supports an approximately constant small sound speed.
Such relations refer to the functions along the cosmological solution
$\phi(a)$. Their field dependence follows from reconstruction.

\subsection{The models compared with the data}
\label{subsec:fitted-models}

We compare four descriptions of the late universe, which differ in
how they specify the expansion history and the sound speed.
$\Lambda$CDM is the reference: pressureless matter with present
density fraction $\Omega_m$, a cosmological constant, and $\cs=0$ for
the clustering component.

The first scalar model keeps this expansion exactly and gives the
scalar a constant sound speed. Its one parameter beyond $\Lambda$CDM,
$\cs^2$, acts only through the pressure that opposes clustering. This
model therefore isolates the question whether the growth data require
pressure.

The minimal model of Eq.~\eqref{eq:minimal} also has one parameter
beyond $\Lambda$CDM. Its constants are the present density of the
square-root term, which replaces $\Omega_m$, and the present sound
speed, which fixes $f$; $V$ then follows from spatial flatness. Unlike
the previous model, its sound speed grows as $a^3$, and $f$ changes
the expansion slightly. As $\cs\to0$ it reduces to $\Lambda$CDM.

The general model leaves the expansion history free. It replaces
$\Omega_m$ by the deceleration parameter at seven redshifts
(Sec.~\ref{subsec:data}) and adds a constant $\cs^2$, giving eight
physical parameters. Here $f$ and $V$ are not parameters:
Sec.~\ref{sec:reconstruction} obtains them from the fitted expansion
and sound speed. An intermediate model uses the same free expansion
with a constant $f$ in place of a constant $\cs$.

In every scalar model the sound speed, or equivalently $f$,
distinguishes a single unified field from a pressureless clustering
component with the same expansion history. Galaxies may also be treated as a separate
pressureless component (Sec.~\ref{subsec:tracers}); its share of the
matter is fixed, so it adds no parameter.

\section{Reconstructing the field functions}
\label{sec:reconstruction}

\subsection{The general map}

Let $\rhoe$ and $\pe$ denote the density and pressure of other,
separately conserved components, such as baryons and radiation. The
Friedmann equations determine the scalar density and enthalpy:
\begin{equation}
 \rho_\phi=3H^2-\rhoe,\qquad
 \rho_\phi+p_\phi=-2\dot H-(\rhoe+\pe).
 \label{eq:inventory}
\end{equation}
Solving Eq.~\eqref{eq:fluid-bi} then gives
\begin{equation}
 \boxed{\begin{aligned}
 f(z)&=\frac{\cs(\rho_\phi+p_\phi)}{1-\cs^2},\\
 V(z)&=\rho_\phi-\frac{\rho_\phi+p_\phi}{1-\cs^2},\\
 \dot\phi&=\sqrt{\alpha(1-\cs^2)} .
 \end{aligned}}
 \label{eq:reconstruction}
\end{equation}
This extends the standard reconstruction
\cite{Bertacca2008b} by explicitly keeping the external components.
The dependence on redshift is algebraic. Choosing $\dot\phi>0$,
the dependence on $\phi$ follows from one quadrature:
\begin{equation}
 \phi(z)=\phi_0-\int_0^z
 \frac{\sqrt{\alpha[1-\cs^2(\tilde z)]}}
 {(1+\tilde z)H(\tilde z)}\,\dd\tilde z .
 \label{eq:field-map}
\end{equation}
Because $\phi$ is monotonic, $z$ can be eliminated to obtain
$f(\phi)$ and $V(\phi)$ along the trajectory.

The construction requires $\rho_\phi>0$,
$\rho_\phi+p_\phi>0$ and $0<\cs^2<1$. Conservation of the external
fluids and the Einstein equations imply conservation of the scalar,
which, for $\dot\phi\neq0$, is its equation of motion. The reconstructed
history is consequently a solution of both the scalar and Einstein
equations. Its domain and the freedom in field normalization are
specified in Sec.~\ref{subsec:scope}.

The additional restriction $V\geq0$ is equivalent to
\begin{equation}
 V=-\frac{p_\phi+\cs^2\rho_\phi}{1-\cs^2}\geq0
 \quad\Longleftrightarrow\quad \cs^2\leq-w_\phi .
 \label{eq:positive}
\end{equation}
We impose it in the baseline fits to keep the potential contribution
nonnegative. It is a model restriction, not a stability condition.
For small $\cs$, the reconstruction reads
$f\simeq\cs(\rho_\phi+p_\phi)$ and
$V\simeq-p_\phi$. More precisely,
$V=-p_\phi-\cs^2(\rho_\phi+p_\phi)/(1-\cs^2)$, so the approximation
to $V$ can fail where the background pressure approaches zero.

\subsection{A useful example: a \texorpdfstring{$\Lambda$CDM}{LCDM} expansion}

For a scalar alone with
$\rho_\phi=\rho_{d0}a^{-3}+\Lambda$,
$p_\phi=-\Lambda$ and constant $\cs=c_\star$, the map gives
\begin{equation}
 f=\frac{c_\star\rho_{d0}a^{-3}}{1-c_\star^2},\qquad
 V=\Lambda-\frac{c_\star^2\rho_{d0}a^{-3}}{1-c_\star^2}.
 \label{eq:example}
\end{equation}
The varying pressure contributions cancel in the homogeneous
background, but the perturbations still have sound speed $c_\star$.
Thus an exactly $\Lambda$CDM expansion does not imply
$\Lambda$CDM growth.

For completeness, write $H_\Lambda=\sqrt{\Lambda/3}$ and
$a^3=(\rho_{d0}/\Lambda)\sinh^2\tau$. Since $\dot\phi$ is constant,
\begin{equation}
 \begin{aligned}
 \tau(\phi)&=\frac{3H_\Lambda(\phi-\phi_B)}
                   {2\sqrt{\alpha(1-c_\star^2)}},\\
 f(\phi)&=\frac{c_\star\Lambda}{1-c_\star^2}
                  \operatorname{csch}^2\tau(\phi),\\
 V(\phi)&=\Lambda-c_\star f(\phi).
 \end{aligned}
 \label{eq:example-field}
\end{equation}
Here $\phi_B$ is the field value at $a=0$ in the formal background
solution. A decreasing prefactor and a potential approaching a
plateau therefore realize the desired history. If $V\geq0$ is imposed,
the construction is restricted to
$a^3\geq c_\star^2\rho_{d0}/[(1-c_\star^2)\Lambda]$.
This is a late-time construction; it does not assume that the constant
sound speed $c_\star$ persists into the very early Universe.

\section{Data and inference}
\label{sec:inference}

\subsection{Distances and the expansion history}
\label{subsec:data}

We use 52 late-time measurements: 13 DESI DR2 BAO distances at
$0.295\leq z\leq2.33$~\cite{DESI2025}, 22 Union3 supernova
distance moduli, given at the nodes of a spline in redshift at
$0.05\leq z\leq2.26$~\cite{Union3}, and 17 growth
amplitudes at $0.07\leq z\leq1.944$
\cite{SongPercival2009,BlakeGAMA2013,BlakeWiggleZ2012,Zhao2019,
DESIDR1FS2024,Qin2025}.
BAO provide a standard ruler, the sound horizon $r_d$, while supernovae
constrain luminosity distances up to a common calibration. Growth
amplitudes constrain peculiar velocities and therefore the effect of
pressure on clustering.

The growth sample consists of power-spectrum measurements for which
an effective wavenumber can be assigned; Table~SI of the Supplemental Material~\cite{UDMsupplement}
lists the inputs.
The lowest-redshift DESI peculiar-velocity measurement is $\fg\sigma_8=0.440\pm0.088$ at $z=0.07$, using the
symmetrized uncertainty of the power-spectrum
analysis~\cite{Qin2025}. Thirteen other entries in the repository
compilation are excluded because they use correlation functions or
peculiar-velocity analyses without a stated wavenumber range. This defines the sample used throughout the analysis.

The likelihood retains the correlations within each BAO distance pair,
the full supernova covariance, and the WiggleZ and eBOSS growth
covariance blocks. Other growth measurements and the three data classes
are treated as independent. The inputs, scale
assignments and covariance matrices are provided in the accompanying
repository~\cite{UDMrepository}.

For the main posterior analysis, a single effective scalar represents
all matter and dark energy; radiation is negligible over the fitted
range. Baryons are included in this one-fluid bookkeeping and are
separated in the tracer test below. We fit the deceleration parameter
\begin{equation}
 q=-1-\frac{\dd\ln H}{\dd\ln a},\qquad
 w_\phi=\frac{2q-1}{3},
 \label{eq:q}
\end{equation}
with a cubic spline in $\ln(1+z)$ through the seven BAO redshifts
\begin{equation}
 z_i=\{0.295,\,0.510,\,0.706,\,0.934,\,1.321,\,1.484,\,2.330\}.
 \label{eq:nodes}
\end{equation}
We use a spline rather than an equation of state with two fixed
constants, so that the shape of the expansion history, and hence of
the reconstructed $f$ and $V$, is not imposed in advance. The nodes
coincide with the BAO redshifts, where distances are measured. The
cost is a larger number of parameters, which the model comparison of
Sec.~\ref{subsec:bounds} takes into account.
Not-a-knot boundary conditions are used: the first two intervals
share a cubic polynomial, as do the last two. Below $z=0.295$ the
first polynomial is continued to zero. There is no independent
low-redshift node, so present-day quantities inferred from this
segment must be interpreted as extrapolations.

Writing $E=H/H_0$ and $A=c/(H_0r_d)$,
\begin{align}
 E(z)&=\exp\left[\int_0^z\frac{1+q(z')}{1+z'}\,\dd z'\right],
 \label{eq:E}\\
 \frac{D_H}{r_d}&=\frac{A}{E},\qquad
 \frac{D_M}{r_d}=A\int_0^z\frac{\dd z'}{E(z')}, \nonumber\\
 \frac{D_V}{r_d}&=\left[z\left(\frac{D_M}{r_d}\right)^2
                      \frac{D_H}{r_d}\right]^{1/3},
 \label{eq:distances}\\
 \mu_{\rm th}&=5\log_{10}\!\left[(1+z)D_M/r_d\right]+\mathcal M .
 \label{eq:mu}
\end{align}
The free offset $\mathcal M$ absorbs the supernova calibration.
These data determine the expansion shape and $H_0r_d$, rather than
$H_0$ and $r_d$ separately.

\subsection{Growth and the observable velocity}
\label{subsec:growth}

To distinguish density growth from the velocity measured by the data,
define
\begin{equation}
 \begin{aligned}
 D&=\frac{\delta\rho_{\phi,\mathrm{com}}}{\rho_\phi+p_\phi},&
 v&=-\frac{\vartheta}{aH}=D_{,N}+\beta D,\\
 \beta&=\frac{p_{\phi,N}}{\rho_\phi+p_\phi},&
 \fg&=\frac vD .
 \end{aligned}
 \label{eq:growth-variables}
\end{equation}
Here $\vartheta$ is the divergence of the scalar-flow velocity in
Newtonian gauge, and ``com'' denotes the comoving density perturbation.
The sign makes $v$ positive for infall. On a $\Lambda$CDM background,
$\rho_\phi+p_\phi$ is the matter density, $\beta=0$, and
$D$ and $\fg$ reduce to the usual matter contrast and logarithmic
growth rate. For changing background pressure, however, replacing
$v$ by $D_{,N}$ would give the wrong velocity observable.

\begin{figure*}[t]
 \centering
 \includegraphics[width=\linewidth]{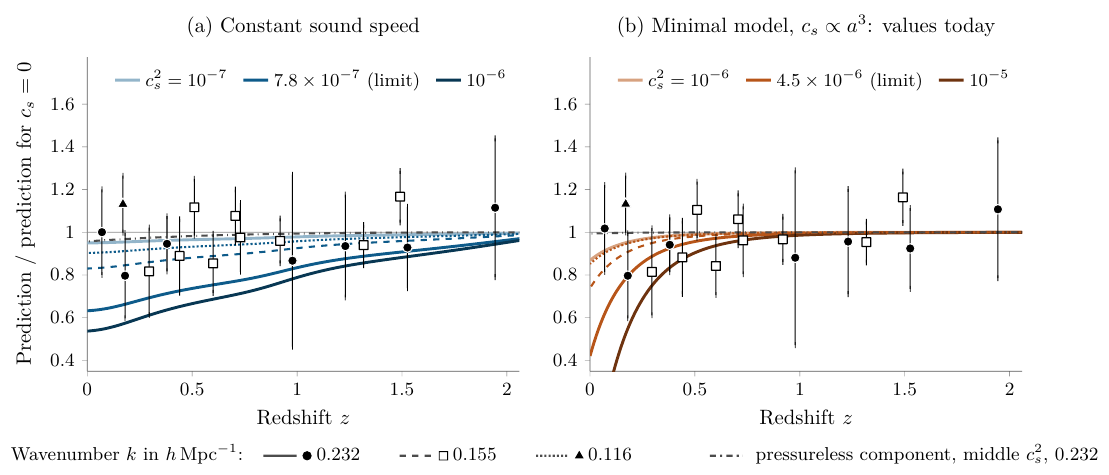}
 \caption{Growth predictions divided by those with zero sound speed
 on the same background, at fixed $\sref$. Solid curves use
 $k\simeq0.232\,\hMpc$ and the three labeled sound speeds.
 Dashed and dotted curves use the other wavenumber groups at the
 middle sound speed, the one-fluid 95\% limit. Points are measurements
 divided by the zero-sound-speed best-fit prediction.
 All curves start at unity at $z=2.33$, outside the plotted range.
 Dash-dotted curves show the velocity of a separate pressureless
 component with 15.6\% of the matter, at the middle sound speed and
 largest wavenumber. (a) Constant sound speed on the best-fitting
 general background. (b) Minimal model, labeled by $\cs^2$ today;
 the pressureless-component curve is almost indistinguishable from
 unity. In the actual fits, the free amplitude absorbs part of the
 displayed suppression.}
 \label{fig:response}
\end{figure*}

The convenient integration variable is
$y=(1+w_\phi)D=\delta\rho_{\phi,\mathrm{com}}/\rho_\phi$.
For a single scalar, the exact linear system is
\begin{equation}
 \begin{aligned}
 y_{,N}&=3w_\phi y+(1+w_\phi)v,\\
 v_{,N}&=-(1-q)v+
  \left[\frac32-\frac{\cs^2 k^2}
                  {(1+w_\phi)a^2H^2}\right]y .
 \end{aligned}
 \label{eq:growth}
\end{equation}
Appendix~\ref{app:equations} gives a short derivation. The system uses
only $q$ and $w_\phi$, without derivatives of the fitted spline.
The pressure term opposes gravitational infall. Their instantaneous
balance defines
\begin{equation}
 \cJ(k,z)=\sqrt{1+q}\,\frac{aH}{k}.
 \label{eq:jeans}
\end{equation}
Even below this threshold, pressure slows growth, and the effect
accumulates over time. Consequently a likelihood bound need not
coincide with $\cs=\cJ$. Figure~\ref{fig:response} shows how the
suppression depends on time, scale and sound-speed history.

In the flexible-background fit, growth starts at $z=2.33$ with
$D=1$ and $\fg=1$ at every wavenumber. The physical interpretation of this initial condition is given in
Sec.~\ref{subsec:scope}. The starting rate is the
matter-era growing-mode value. For $\Lambda$CDM and the minimal model,
whose earlier background is specified, the growing-mode rate is
computed from that background; it is about $0.968$ at $z=2.33$ for
the best-fitting matter fraction.

We compare the reported amplitudes with
\begin{equation}
 [\fg\sigma_8]_{\rm th}(k,z)
    =\sref\,\frac{v(k,z)}{D(0,\zref)},\qquad \zref=0.51.
 \label{eq:observable}
\end{equation}
The denominator is the solution without the pressure-gradient term;
the zero argument denotes the $k\to0$ evolution limit. The amplitude
$\sref$ is free. For scale-independent growth it is $\sigma_8(\zref)$.
When growth depends on scale, Eq.~\eqref{eq:observable} is an effective
prediction for a published compressed amplitude, not an integration
of the predicted power spectrum over an $8\,h^{-1}\,\mathrm{Mpc}$
window.

Each measurement was fitted over a range of scales, which we represent
by the root-mean-square wavenumber weighted by the number of modes:
\begin{equation}
 \keff^2=\frac35\,
 \frac{k_{\max}^5-k_{\min}^5}{k_{\max}^3-k_{\min}^3}.
 \label{eq:keff}
\end{equation}
The resulting values span $0.116$--$0.233\,\hMpc$. We use
$k_{\min}=0.05\,\hMpc$ for GAMA, where an explicit lower endpoint is
unavailable, and the interval $0<k<0.2\,\hMpc$ of
Ref.~\cite{Blake2011c} for WiggleZ. For the $z=0.07$ measurement the
baseline interval is $0.025<k<0.30\,\hMpc$, giving
$\keff=0.232\,\hMpc$; we also test the narrower momentum-spectrum
interval ending at $0.1\,\hMpc$. With $k$ in $\hMpc$,
$c/H_0=2997.92\,h^{-1}\,\mathrm{Mpc}$ fixes $k/(aH)$ without a
separate $H_0$ calibration.

The six DESI DR1 full-shape entries are actually
$\fg\sigma_{s8}$, defined relative to the analysis template; we use
them as approximate $\fg\sigma_8$ values~\cite{DESIDR1FS2024}.
No Alcock--Paczy\'nski rescaling of the growth values is applied.
Because the pressure term scales as
$\cs^2 k^2$, changing the adopted scale directly changes the inferred
sound-speed bound.

\subsection{Pressureless galaxies}
\label{subsec:tracers}

The one-fluid prescription compares the measurements with $v$, the
scalar-flow velocity. To test this assumption we also evolve a
pressureless component coupled to the scalar by gravity. Let
$\delta_b$, $v_b$ and $\Omega_b(z)$ be its density contrast, velocity
variable and fraction of the total density. On subhorizon scales,
\begin{equation}
 \begin{aligned}
 y_{,N}&=3w_\phi y+(1+w_\phi)v,\\
 v_{,N}&=-(1-q)v+S-\frac{Qy}{1+w_\phi},\\
 \delta_{b,N}&=v_b,\qquad v_{b,N}=-(1-q)v_b+S,\\
 S&=\frac32[(1-\Omega_b)y+\Omega_b\delta_b],\qquad
 Q=\frac{\cs^2k^2}{a^2H^2}.
 \end{aligned}
 \label{eq:two-fluid}
\end{equation}
Here $w_\phi=(2q-1)/[3(1-\Omega_b)]$ is the scalar equation of state,
whereas $q$ describes the total background.
Only the scalar velocity feels the direct pressure force. Both
components start with $D=\delta_b=1$ and the same velocity at
$z=2.33$. The observable uses $v_b$ in place of $v$ in
Eq.~\eqref{eq:observable}, with the corresponding pressure-free
normalization.

The adopted pressureless share is 15.6\% of the matter, motivated by
the baryon fraction~\cite{Planck2018}. For the flexible background its
present density is set to 15.6\% of the matter density in the
$\Lambda$CDM fit. Separating baryons is known to alter unified-fluid
clustering predictions substantially~\cite{Beca2003}.
The reason is causal: pressure first slows the scalar, then changes
its density and the gravitational potential, and only through that
potential changes the pressureless velocity. This delayed response
is particularly important when the sound speed rises rapidly only
at late times.

\subsection{Likelihood and physical restrictions}
\label{subsec:statistics}

The joint Gaussian likelihood is
\begin{equation}
 \chi^2=\sum_j\boldsymbol r_j^{\mathsf T}C_j^{-1}\boldsymbol r_j,
 \label{eq:likelihood}
\end{equation}
where $j$ labels BAO, supernovae and growth. Besides the physical
parameters of Sec.~\ref{subsec:fitted-models}, every model has three
calibration parameters: $A=c/(H_0r_d)$, which sets the BAO distance
scale; $\sref$, which normalizes the growth predictions of
Eq.~\eqref{eq:observable}; and the supernova offset $\mathcal M$. The
data constrain these combinations, not $H_0$, $r_d$ or the absolute
supernova magnitude separately. $\Lambda$CDM therefore has four
parameters, the $\Lambda$CDM expansion with constant $\cs$ and the
minimal model five, and the general and intermediate models eleven.

In the one-fluid general fit the regular branch and $V\geq0$ require
\begin{equation}
 -1<q\leq\frac{1-3\cs^2}{2}.
 \label{eq:domain}
\end{equation}
These conditions are imposed on 3201 points equally spaced in
$\ln(1+z)$ over $0\leq z\leq2.33$. No Jeans-threshold cut is imposed:
the likelihood determines how much suppression is allowed.
The general pressureless-tracer profiles retain the same restriction
on total $q$; this is sufficient for $V\geq0$ in that case.
The additional scalar-enthalpy condition
$1+q>3\Omega_b/2$ is satisfied throughout the relevant portions of the
profiles, including their limits.

For posterior sampling we use a uniform prior on
$\log_{10}\cs^2$ between $-12$ and $-2$. The other priors are uniform:
$q_i\in(-3,9)$, $A\in(1,500)$, $\sref\in(0.1,2)$ and
$\mathcal M\in(-10,60)$. The ensemble sampler
\textsc{emcee}~\cite{ForemanMackey2013} uses 40 walkers and
60\,000 steps; after discarding 20\,000 steps and retaining every
20th step, 80\,000 samples remain. Unless specified otherwise,
parameter intervals are medians and equal-tailed 68\% ranges.

Our main upper bounds use the profile likelihood: at each fixed
sound speed, all other parameters are refitted, and the upper limit
is where $\chi^2$ rises by $2.71$ above its minimum. This avoids a
prior on the sound speed, although it retains the model restrictions.
We use the conventional one-sided Gaussian 95\% level and refer to
these as nominal 95\% bounds; its simulation calibration is described
in Sec.~\ref{subsec:scope}. Posterior bounds are reported separately
because they depend on the lower cutoff of the logarithmic prior.

\section{Results}
\label{sec:results}

\subsection{Fit quality and the sound-speed bounds}
\label{subsec:bounds}

Table~\ref{tab:results} summarizes the principal fits and limits.
The comparison with $\Lambda$CDM separates two questions. Whether the
growth data require pressure is answered by the two models with one
parameter beyond $\Lambda$CDM: they improve $\chi^2$ by at most about
$1$, and the Akaike and Bayesian criteria, $\chi^2+2n$ and
$\chi^2+n\ln52$ for $n$ parameters, are higher than for $\Lambda$CDM.
Whether the distances favor a free expansion history is answered by
the general model. Its improvement of $14.3$ uses seven additional
parameters and comes mainly from distances: about $6.0$ from BAO,
$7.5$ from supernovae and only $0.8$ from growth. The Akaike criterion
ranks it equally with $\Lambda$CDM, while the Bayesian criterion
favors $\Lambda$CDM. We therefore claim no preference for a finite
sound speed or for the flexible expansion history; $\Lambda$CDM
remains the most economical description of these data.

\begin{table*}[t]
 \caption{Main fits and nominal 95\% upper limits. Fit quality and
 posterior limits refer to the one-fluid analysis. The last column
 gives separate profile fits using the pressureless-component
 velocity and the adopted 15.6\% matter share. The general
 pressureless fit has $\chi^2_{\min}=33.51$. Limits refer to constant
 $\cs^2$ except for the minimal model, where they refer to
 $\cs^2(z=0)$. Posterior bounds use the logarithmic prior of
 Sec.~\ref{subsec:statistics}; profile bounds use
 $\Delta\chi^2=2.71$. The first two rows start in the background
 growing mode; the other rows use $\fg=1$ at $z=2.33$.}
 \label{tab:results}
 \centering
 \begin{tabular}{@{}lccccc@{}}
 \toprule
 & & &\multicolumn{2}{c}{One-fluid limit}&Pressureless galaxies\\
 \cmidrule(lr){4-5}
 Model&Parameters&$\chi^2_{\min}$&Profile&Posterior&Profile\\
 \midrule
 $\Lambda$CDM&4&47.52&---&---&---\\
 Minimal: constant $f,V$&5&47.31&
 $4.5\times10^{-6}$&$1.8\times10^{-6}$&$8.0\times10^{-4}$\\
 $\Lambda$CDM expansion, constant $\cs$&5&46.49&
 $7.0\times10^{-7}$&$3.8\times10^{-7}$&$8.5\times10^{-6}$\\
 General: spline expansion, constant $\cs$&11&33.17&
 $7.8\times10^{-7}$&$3.6\times10^{-7}$&$8.8\times10^{-6}$\\
 \bottomrule
 \end{tabular}
\end{table*}

\begin{figure*}[t]
 \centering
 \includegraphics[width=\linewidth]{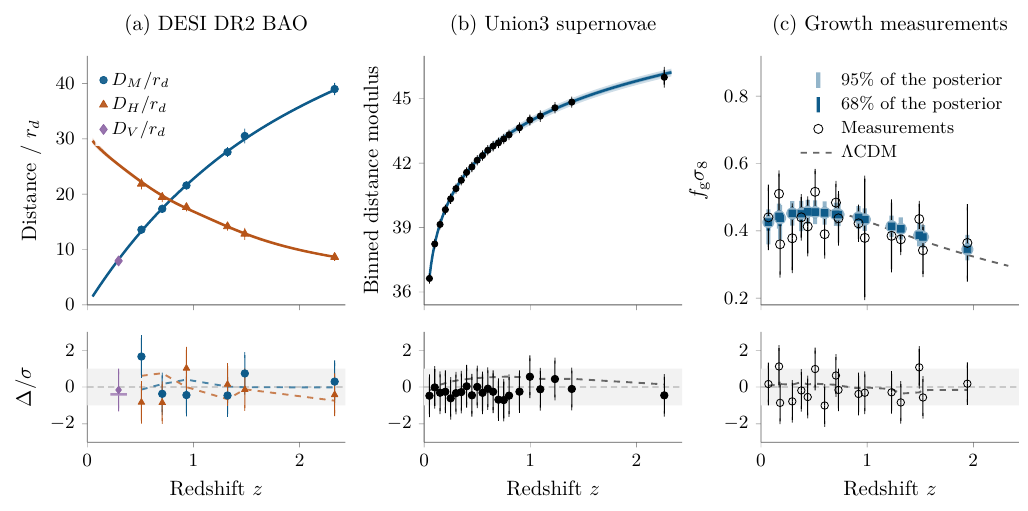}
 \caption{The one-fluid general model and the data.
 Upper panels: (a) BAO distances $D_M/r_d$ (blue), $D_H/r_d$
 (orange), and $D_V/r_d$ (diamond); (b) supernova distance moduli;
 (c) growth amplitudes. Curves and bands show posterior medians
 and pointwise 68\% and 95\% intervals. Growth predictions are
 evaluated at the individual $\keff$ values and shown as bars.
 The dashed growth curve is the best-fitting $\Lambda$CDM model.
 Lower panels: data minus posterior median in units of diagonal
 measurement errors; dashed lines give $\Lambda$CDM minus the median.
 The likelihood uses the covariances described in
 Sec.~\ref{subsec:data}.}
 \label{fig:observables}
\end{figure*}

Figure~\ref{fig:observables} shows the one-fluid general fit to the
three data classes. Its $\chi^2$ contributions are $4.97$, $20.63$
and $7.57$ for BAO, supernovae and growth, respectively. The growth
amplitude is $\sref=0.562^{+0.050}_{-0.045}$. Its interpretation is
the effective normalization of Eq.~\eqref{eq:observable}; it is not
directly a measurement of present-day matter $\sigma_8$.
The general model and $\Lambda$CDM both have growth $\chi^2$ values
well below the number of
growth measurements; their interpretation is discussed in
Sec.~\ref{subsec:scope}.

\begin{figure*}[t]
 \centering
 \includegraphics[width=\linewidth]{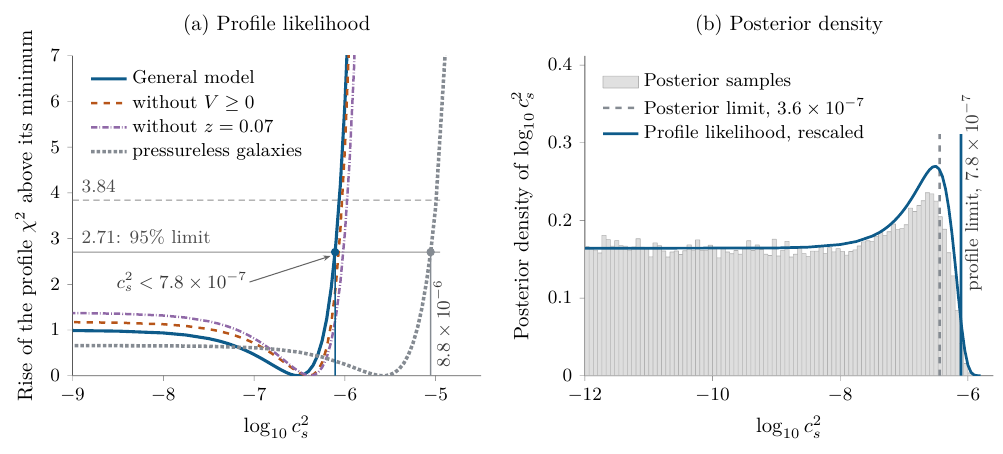}
 \caption{Constraints on a constant sound speed. (a) Profile
 $\Delta\chi^2$, measured from each fit's own minimum: the one-fluid
 general model, its variants without $V\geq0$ or without the
 $z=0.07$ measurement, and the pressureless-galaxy fit.
 Horizontal lines mark $2.71$ and $3.84$; vertical lines mark the
 baseline one-fluid and pressureless profile limits.
 (b) One-fluid posterior density of $\log_{10}\cs^2$ from the
 80\,000 stored samples. The curve is
 $\exp(-\Delta\chi^2/2)$, scaled to the flat part of the histogram;
 dashed and solid vertical lines mark the posterior and profile
 bounds. Below about $10^{-8}$, the lower prior cutoff controls
 how much probability lies in the unresolved small-sound-speed regime.}
 \label{fig:sound-posterior}
\end{figure*}

For a constant sound speed, the one-fluid profile reaches its minimum
at $\cs^2=3.1\times10^{-7}$, but its value at zero sound speed is only
$0.99$ higher. There is no significant detection. The upper limit is
\begin{equation}
 \cs^2<7.8\times10^{-7}
 \quad\hbox{(one fluid, nominal 95\% profile)}.
 \label{eq:bound-one}
\end{equation}
This corresponds to $\cs<260\,\mathrm{km\,s^{-1}}$ and
$\gamma>1130$. The $\Delta\chi^2=3.84$ crossing is
$8.7\times10^{-7}$. The corresponding posterior limit,
$3.6\times10^{-7}$, is smaller because the data are insensitive to
$\cs^2\lesssim10^{-8}$. A logarithmic prior extending to $10^{-12}$
assigns substantial probability to this unresolved region
(Fig.~\ref{fig:sound-posterior}). Raising the lower cutoff to
$10^{-8}$ gives $5.5\times10^{-7}$; a prior uniform in $\cs^2$
gives approximately $7.5\times10^{-7}$. The profile limit is the
more useful summary of the likelihood's sensitivity.

The smallest Jeans threshold among the growth measurements is
$\cJ^2=(1.38^{+0.15}_{-0.14})\times10^{-6}$, at $z=0.18$ and
$\keff=0.233\,\hMpc$. The one-fluid bound lies below it, as
discussed after Eq.~\eqref{eq:jeans}. The accumulated suppression is strongest in the three
low-redshift measurements at $z=0.07$, $0.18$ and $0.38$, which have
nearly the same large effective wavenumber.

For the minimal model the bound is on the present sound speed:
\begin{equation}
 \cs^2(z=0)<4.5\times10^{-6}
 \quad\hbox{(one fluid, nominal 95\% profile)}.
 \label{eq:bound-minimal}
\end{equation}
It is weaker than the constant-sound-speed bound because the field
was much colder in the past. At $\zref=0.51$ this limit corresponds
to $\cs^2\simeq3.8\times10^{-7}$. Pressure suppression is concentrated
at very low redshift, as Fig.~\ref{fig:response}(b) shows.
The bound on the extra parameter is $f/(3H_0^2)<6.5\times10^{-4}$,
for a best-fitting square-root density fraction near $0.303$.
An intermediate fit with constant $f$ but free potential and
expansion gives $\chi^2_{\min}=33.82$ and
$f/(3H_0^2)<9.2\times10^{-4}$. It supports the same conclusion:
growth restricts the prefactor even when the potential is not fixed.

Using the pressureless-component velocity changes the main bounds to
\begin{equation}
 \begin{aligned}
 \cs^2&<8.8\times10^{-6}&&\text{(general model)},\\
 \cs^2(z=0)&<8.0\times10^{-4}&&\text{(minimal model)},
 \end{aligned}
 \label{eq:bound-tracer}
\end{equation}
at the same nominal profile level. The increases are factors of about
11 and 180. The larger change in the minimal model follows from its
late onset of pressure, which leaves little time for the delayed
response described in Sec.~\ref{subsec:tracers}. For illustration, on $\Lambda$CDM-like backgrounds at
the respective one-fluid limits, the scalar velocity at $z=0.07$
is suppressed by about $36\%$ for constant sound speed and $38\%$
for the minimal model. The pressureless velocity changes by only
about $4\%$ and less than $1\%$, respectively.

For the minimal pressureless-galaxy fit,
$f/(3H_0^2)<7.3\times10^{-3}$, with present scalar square-root
density fraction $0.257$. Distance-only work allowed this parameter
up to approximately $0.33$ at the upper end of a 68\% interval
\cite{ChimentoLazkozSendra2010}. Growth thus adds substantial
sensitivity, although a ratio of these numbers is not a comparison
at equal confidence levels.

\subsection{The reconstructed functions}
\label{subsec:reconstructed}

We apply Eq.~\eqref{eq:reconstruction} to each one-fluid posterior
sample. At constant sound speed, growth bounds the normalization
$f/(\rho_\phi+p_\phi)=\cs/(1-\cs^2)$, while the fitted expansion
largely fixes the redshift dependence. To display that dependence,
define
\begin{equation}
 \mathcal F(z)=\frac{f(z)a^3(z)}{f(\zref)a^3(\zref)},\qquad
 \mathcal V(z)=\frac{V(z)}{V(\zref)} .
 \label{eq:normalized}
\end{equation}
The reference values $\mathcal F=1$ and $\mathcal V\simeq1$ describe
the $\Lambda$CDM reconstruction of Eq.~\eqref{eq:example} for small
sound speed. Indeed, $\mathcal F$ is exactly the normalized
$(\rho_\phi+p_\phi)a^3$, and conservation gives
\begin{equation}
 \frac{\dd}{\dd N}[(\rho_\phi+p_\phi)a^3]=a^3p_{\phi,N}.
 \label{eq:shape}
\end{equation}
Thus $\mathcal F=1$ corresponds exactly to constant background
pressure. The corresponding potential is constant only up to the
sound-speed correction in Eq.~\eqref{eq:example}.

\begin{figure*}[t]
 \centering
 \includegraphics[width=\linewidth]{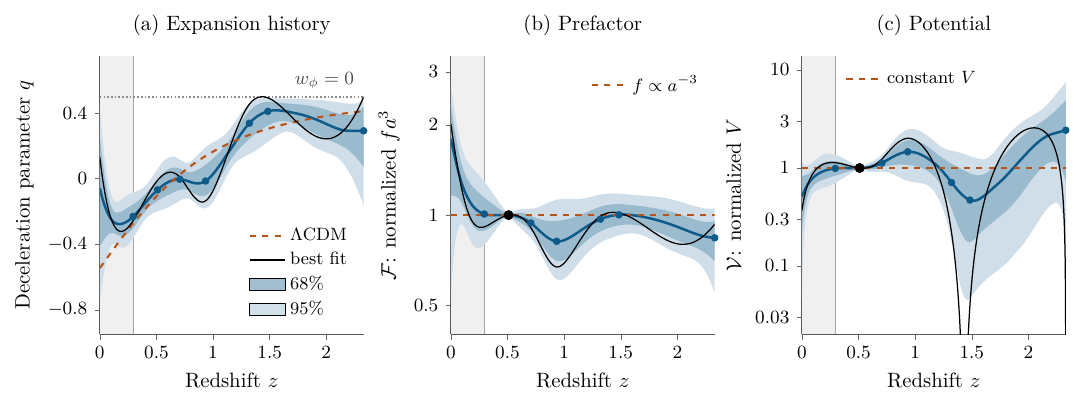}
 \caption{One-fluid reconstruction from the 80\,000 posterior
 samples: medians, pointwise 68\% and 95\% bands, and the best fit
 (thin black). (a) Deceleration parameter, with the best-fitting
 $\Lambda$CDM curve dashed and the small-sound-speed boundary
 $q=1/2$ dotted. (b) Normalized $fa^3$ and (c) normalized $V$,
 defined by Eq.~\eqref{eq:normalized}. Dashed reference lines
 correspond to $f\propto a^{-3}$ and constant $V$.
 Bands close at $\zref=0.51$ by construction. The best fit touches
 $V=0$ near $z=1.4$ and at $z=2.33$, where its potential leaves the
 logarithmic axis. Markers locate the seven spline nodes; shading
 identifies the extrapolated region below $z=0.295$.}
 \label{fig:functions}
\end{figure*}

Figure~\ref{fig:functions} shows $q$, $\mathcal F$ and $\mathcal V$.
At every redshift the 95\% bands of $\mathcal F$ and $\mathcal V$ contain their reference functions,
although their medians depart from them. For example, at $z=0.934$,
$\mathcal F=0.82^{+0.14}_{-0.11}$ and
$\mathcal V=1.46^{+0.46}_{-0.39}$.
The bands are broad near the endpoints and close at $\zref$ by
normalization.

For constant $\cs$, the field changes at a constant rate, making
redshift a monotonic label of $\phi$. We construct the bands at fixed
redshift and normalize them at $\zref$. At a fixed expansion history,
subtracting separately conserved pressureless baryons changes the
scalar enthalpy and hence $f$, while leaving the leading result
$V\simeq-p_\phi$ unchanged. The interpretation of these one-fluid
bands is specified in Sec.~\ref{subsec:scope}.

\section{Physical interpretation and range of validity}
\label{sec:discussion}

\subsection{Why model galaxy motion as pressureless?}
\label{subsec:galaxy-motion}

The largest change in the inferred limits comes from the velocity
assigned to galaxies. The one-fluid prescription is useful for
isolating the response of the scalar, but baryons without a direct
nongravitational coupling to it follow the common gravitational
potential. The center of mass of a compact object is likewise not
automatically carried along by the pressure force acting on a diffuse
scalar background. This motivates the separately evolved pressureless
component of Eq.~\eqref{eq:two-fluid}.

A simple estimate illustrates the distinction. For a pressure gradient
that varies slowly across an object of density $\rho_{\rm obj}$, the
acceleration due to that gradient is of order
\begin{equation}
 \boldsymbol a_{\rm obj}^{(p)}\sim-\frac{\boldsymbol\nabla p}{\rho_{\rm obj}},
 \qquad
 \boldsymbol a_{\rm flow}^{(p)}=-\frac{\boldsymbol\nabla p}{\bar\rho+\bar p}.
 \label{eq:object-pressure}
\end{equation}
Their ratio is suppressed by
$(\bar\rho+\bar p)/\rho_{\rm obj}$ for a dense object. This estimate
assumes an already formed compact object and motivates the tracer
prescription; its nonlinear interpretation is discussed in
Sec.~\ref{subsec:scope}.

The local relation $\cs=f/\rhok$ provides a second useful observation.
On a constant-$\phi$ hypersurface, $f$ is fixed, so a region with larger
$\rhok$ has smaller sound speed. If $\rhok$ also exceeds $V$, its
total pressure-to-density ratio is small. Dense scalar structures
could therefore behave differently from the diffuse cosmological
flow, motivating tests with different pressureless matter shares.

The adopted 15.6\% pressureless share represents baryons. If some
scalar matter also collapses into effectively pressureless structures,
the relevant share could be larger. The detailed tests in the
Supplemental Material show progressively weaker limits as this
fraction increases. With a 70\% share, the tested $\Lambda$CDM-background
and minimal cases have no finite upper limit in the computed range.
Conversely, negligible-density test
particles give the general and minimal bounds
$7.4\times10^{-6}$ and $5.7\times10^{-4}$, respectively. The adopted
matter share is thus part of the physical model.

The delayed response of pressureless velocities explains why these
bounds can be weak even when scalar clustering is strongly affected.
A matter-era expansion of the two-fluid equations makes
this delay explicit; the derivation and its limited regime of validity
are given in the Supplemental Material.

At the pressureless-galaxy limit of the minimal model,
$\cs^2(0)=8.0\times10^{-4}$ corresponds to approximately
$8500\,\mathrm{km\,s^{-1}}$ and a present Jeans wavelength of order
$800\,h^{-1}\,\mathrm{Mpc}$. The scalar is then pressure-supported or
oscillating on the smallest fitted scales. Its contribution to the
gravitational source can be severely reduced while galaxy velocities
still retain memory of earlier growth. Equation~\eqref{eq:bound-tracer}
therefore constrains the velocity response.

\subsection{Which assumptions control the limits?}
\label{subsec:robustness}

The effective wavenumber is the other major sensitivity. Restricting
the $z=0.07$ measurement to $0.025<k<0.1\,\hMpc$, the interval used
for its momentum auto-spectrum, changes the general and minimal
one-fluid limits to $9.4\times10^{-7}$ and $1.0\times10^{-5}$.
The pressureless-galaxy limits become $1.2\times10^{-5}$ and
$1.3\times10^{-3}$. Alternative scale assignments for the full sample
change the constant-sound-speed limit on a $\Lambda$CDM background by
factors of about $0.6$--$2.3$. The observational domain of these tests is discussed in
Sec.~\ref{subsec:scope}.

The initial conditions encode assumptions about the unmodeled past.
For constant sound speed, starting pressure suppression at $z=2.33$
gives the pressureless velocity little time to respond. On a
$\Lambda$CDM background, including pressure from $z=10$ changes its
bound from $8.5\times10^{-6}$ to $3.8\times10^{-6}$; starting at
$z=100$ gives $3.0\times10^{-6}$. The minimal model is much less
sensitive because its sound speed decreases rapidly toward the past.

Removing $V\geq0$ changes the one-fluid general profile limit only
from $7.8\times10^{-7}$ to $8.6\times10^{-7}$, but the restriction
substantially shapes the background posterior: only about 4\% of
the unrestricted samples satisfy it. The extrapolation below the
lowest spline node is also weakly constrained. It gives
$q_0=-0.06^{+0.32}_{-0.36}$, with 43\% of samples decelerating today;
these values describe the extrapolated segment of the spline.
The posterior sound-speed limit changes little when samples are
separated by the sign of $q_0$.

The Supplemental Material supplies the complete assumptions table,
alternative fits, tracer-fraction and starting-redshift tests, growth
inputs and covariance matrices, and numerical validation.

\subsection{Comparison with earlier constraints}
\label{subsec:literature}

The closest comparison is the affine-fluid model
$p=p_0+\alpha_a\rho$~\cite{Balbi2007}, whose adiabatic sound speed is
$\cs^2=\alpha_a$. Here $\alpha_a$ is unrelated to the field-normalization
constant $\alpha$ in our Lagrangian. For $\alpha_a\ll1$, its expansion
is nearly $\Lambda$CDM, making it particularly relevant to our
constant-sound-speed fit on that background. Using cosmic microwave background (CMB) and luminous
red galaxy power-spectrum data with separate baryons,
Ref.~\cite{Pietrobon2008} reported
\begin{equation}
 \alpha_a=(0.2\pm4)\times10^{-7}.
 \label{eq:affine-comparison}
\end{equation}
The quoted summary does not specify the uncertainty convention;
the following comparison is therefore one of numerical scales.

Our one-fluid limit $7.0\times10^{-7}$ on a $\Lambda$CDM background
is of a comparable numerical scale. With pressureless galaxies and
the adopted baryon share, however, the corresponding limit is
$8.5\times10^{-6}$, about twenty times the quoted uncertainty scale
in Eq.~\eqref{eq:affine-comparison}. The earlier analysis uses the CMB
and the shape of the density power spectrum, while ours uses late-time
distances and compressed velocity amplitudes, with a finite starting
redshift for pressure effects. Their different sensitivity is
therefore physically expected.

Other analyses constrain related, but not identical, parameters.
Generalized-dark-matter fits have found
$\cs^2<3.21\times10^{-6}$ at 99.7\% confidence
\cite{ThomasKoppSkordis2016}, while a separate late-time analysis
found $\cs^2<10^{-5.9}$ at 99\% confidence from linear observables
\cite{KunzNesserisSawicki2016}. Different pressure histories,
backgrounds, additional fluid parameters and data prevent a direct
ranking of these bounds against ours. In particular, a limit on a
constant sound speed cannot be transferred to the present sound speed
of the minimal model without evolving its $a^3$ history.

The contribution of the present analysis is the connection between
a simple kinetic criterion, a flexible late-time reconstruction,
and an explicit comparison of scalar-flow and pressureless-galaxy
velocities. The reconstruction translates the fitted expansion and
pressure response into field functions, while the tracer comparison
identifies the observational assumption with the largest effect on
the limits.

\subsection{Validity as an effective field theory}
\label{subsec:eft}

Positive kinetic coefficients and $\cs^2>0$ establish linear stability,
but do not determine the energy at which scalar self-interactions
become strong. To estimate that scale, restore
$M_{\rm Pl}=(8\pi G)^{-1/2}$ and set $\hbar=c=1$. Write
$\delta\phi=\dot\phi\,\pi$, where $\pi(t,\boldsymbol x)$ is the local
time shift of the background field. At sufficiently high frequencies
to neglect mixing with the metric, and for coefficients varying slowly
over an interaction time, the derivative interactions associated with
the small-sound-speed operator give the estimate~\cite{Cheung2008}
\begin{equation}
 \begin{aligned}
 \Lambda_E^4&\sim16\pi^2M_{\rm Pl}^2|\dot H|
                  \frac{\cs^5}{1-\cs^2}\\
 &=8\pi^2(\rho_\phi+p_\phi)\frac{\cs^5}{1-\cs^2}.
 \end{aligned}
 \label{eq:interaction-cutoff}
\end{equation}
The equality holds for a scalar-only background. We use this
order-of-magnitude estimate to compare the interaction scale with
cosmological energies and momenta. The time-shift field $\pi$
is distinct from the numerical constant in Eq.~\eqref{eq:interaction-cutoff}.

For a comoving mode $k$, the physical momentum is $k/a$ and its acoustic
frequency is $\cs k/a$; the momentum associated with the estimated
energy scale is $\Lambda_E/\cs$. As a late-time benchmark, take
$E^2=0.3a^{-3}+0.7$, $H_0=70\,\mathrm{km\,s^{-1}\,Mpc^{-1}}$,
$z=0.38$ and $\cs^2=7.8\times10^{-7}$. Then
$\Lambda_E\sim1.1\times10^{-6}\,\mathrm{eV}$ and
$\Lambda_E/\cs\sim1.2\times10^{-3}\,\mathrm{eV}$.
For $k=0.3\,\hMpc$, the physical momentum is
$1.9\times10^{-30}\,\mathrm{eV}$ and the acoustic frequency is
$1.6\times10^{-33}\,\mathrm{eV}$, comparable to
$\hbar H\simeq1.8\times10^{-33}\,\mathrm{eV}$. These cosmological
scales are more than $10^{26}$ below the corresponding estimates.
The interpretation of this hierarchy is given in
Sec.~\ref{subsec:scope}.

For constant $f$ and $V$, the enthalpy expression and $\cs=f/\rhok$
give
\begin{equation}
 \Lambda_E^4\sim8\pi^2\frac{f^5}{\rhok^4},
 \qquad \Lambda_E\propto a^3\quad(\cs^2\ll1).
 \label{eq:minimal-cutoff}
\end{equation}
The estimate decreases toward the past while $H$ increases. With
$h=0.7$, present square-root density fraction $0.3$,
$\cs^2(0)=10^{-6}$, and $\Omega_rh^2=4.18\times10^{-5}$ included in
the expansion rate, it gives $\Lambda_E(0)\simeq9.8\times10^{-7}\,\mathrm{eV}$,
$\Lambda_E/H\simeq2\times10^{13}$ at $z=1100$, and
$\Lambda_E\sim H$ at $z\simeq5.9\times10^5$. Here the scalar enthalpy
is used for the interaction estimate; radiation enters $H$.
The crossing redshift scales as the fourth root of $\cs(0)$ in this
benchmark. This comparison locates the early-time boundary suggested
by the interaction estimate.

For small sound speed at fixed enthalpy, $\Lambda_E\propto\cs^{5/4}$ and vanishes as
$\cs\to0$.

\subsection{Scope and interpretation}
\label{subsec:scope}

\emph{Model and reconstruction.} The linear sound-speed law is our
criterion for selecting the Born--Infeld form within the stated
nonoscillating scalar class; other small-sound-speed models remain
possible. The underlying Lagrangian, reconstruction and minimal model
have the precedents cited in the Introduction. A constant potential
supplies acceleration without explaining the origin of vacuum energy.
Without $V\geq0$, the one-fluid calculation constrains any perfect
fluid without anisotropic stress with the same expansion, rest-frame
sound speed, initial conditions and velocity prescription. The data
therefore constrain the pressure response rather than identify
Born--Infeld microphysics or establish a universally tighter bound.

Reconstruction determines a solution along the cosmological
trajectory. It leaves the field origin, normalization and functions
outside the sampled range undetermined, and does not establish that
the solution is an attractor. The bands are pointwise in redshift:
different posterior samples have different lookback times, so they
are not bands at a common field value. Their normalization removes
the absolute scales, and containing the reference curves at each
redshift is not a global goodness-of-fit test. They describe the
one-fluid posterior. The pressureless-galaxy calculations reoptimize
the parameters to obtain profile bounds; they do not supply a new
joint posterior reconstruction. Such a reconstruction could change
the expansion bands as well as the scalar enthalpy.

\emph{Observables and statistical interpretation.} The growth sample
is selected by the availability of usable scale ranges. The effective
wavenumber formula is exact for the adopted mode-count weight, but
representing a compressed amplitude by one wavenumber is an
observational approximation. The six DESI template amplitudes are
used as approximate $\fg\sigma_8$ values, and no Alcock--Paczy\'nski
rescaling is applied. Cross-covariances between data classes,
including DESI BAO and growth, are omitted. The three dominant
measurements have $\keff\simeq0.23\,\hMpc$ at $z<0.4$, where
nonlinear corrections cannot be assumed negligible. Sample selection,
these corrections and the omitted correlations have not been tested.
For the six DESI amplitudes, the Supplemental Material tests two
simplifications of our analysis: the comparison with the prediction
at a single wavenumber, and the omission of the Alcock--Paczy\'nski
rescaling. It simulates the DESI power spectra that our models predict
and fits them with amplitudes independent of $k$, as in the DESI
analysis. Fitting the measured power spectra of all
surveys, instead of their published growth amplitudes, would remove
both simplifications. The low growth $\chi^2$
values can reflect conservative errors or neglected correlations;
they do not provide additional evidence for either fitted model.

The nominal 95\% profile level was tested with 4000 simulated data
sets for constant sound speed on a $\Lambda$CDM background, giving
$95.2\pm0.3\%$ coverage near its limit. The Supplemental Material
repeats this test for the general and minimal models, with both
velocity prescriptions: the simulated coverage is close to the nominal
level, and somewhat below it for the general model, whose best fit lies
on the boundary $V=0$. It also repeats, for these two models, the fits
without the three low-redshift measurements and without the six DESI
amplitudes. Numerical
agreement between implementations verifies the stated likelihood,
while its physical and observational assumptions set the domain of
the resulting limits.

\emph{Earlier evolution and effective theory.} Normalizing each mode
separately at the starting epoch does not assume a flat primordial
spectrum. The baseline assumes no prior scale-dependent pressure
suppression. Earlier-start tests quantify sensitivity within the
adopted histories; a transfer-function calculation with the coupled
components and a CMB likelihood would be needed to test the early
universe. Likewise, present-day quantities below the first spline
node describe an extrapolation, not an independent measurement of
present acceleration.

The strong-coupling calculation estimates an interaction scale; it
is not a calculated cutoff for the reconstructed Born--Infeld theory.
Other operators and varying coefficients need separate assessment,
and the high-frequency estimate alone does not analyze modes with
frequency of order $H$. The benchmark supports a large hierarchy at
recombination but does not demonstrate agreement with the CMB or
justify a weakly coupled extrapolation to big-bang nucleosynthesis
and arbitrarily early epochs. Exact $\cs=0$ is a boundary limit of
the regular scalar branch: an unresolved pressure effect in the
likelihood is not a regular, weakly coupled scalar at zero sound speed.

\emph{Nonlinear structures.} Linear stability and growth do not
establish halo formation, survival or freedom from caustics. The
compact-object pressure estimate assumes an object already exists
and a slowly varying external pressure gradient; it is not a force
calculation for a nonlinear Born--Infeld halo. The abundance of dense
scalar structures and any effective pressureless scalar share require
nonlinear evolution~\cite{Avelino2004,FelderKofmanStarobinsky2002}.
Similarly, the absence of caustics for restricted Born--Infeld simple
waves does not establish their absence in general collapse or for
arbitrary field-dependent functions~\cite{MukohyamaNambaWatanabe2016}.
These classical questions are distinct from the strong-coupling
estimate above.

\section{Conclusions}
\label{sec:conclusions}

A squared sound speed linear in $X$ selects the Born--Infeld kinetic
term and provides a transparent unified-dark-sector mechanism:
for $\cs\ll1$, the square-root contribution is matter-like and the
potential supplies negative pressure. Constant $f$ and $V$ give
a minimal extension of $\Lambda$CDM with $\cs\propto a^3$ in the
cold regime. With both functions free, physically admissible
$H(z)$ and $\cs(z)$ reconstruct the scalar along its cosmological
trajectory, also in the presence of separately conserved fluids.

The late-time data require no nonzero sound speed, and none of the
fitted models is preferred over $\Lambda$CDM once its additional
parameters are counted. When galaxy
velocities are identified with the scalar flow, the nominal 95\%
profile bounds are $\cs^2<7.8\times10^{-7}$ for the
constant-sound-speed general model and $\cs^2(z=0)<4.5\times10^{-6}$
for the minimal model. For pressureless galaxies with the adopted
baryon share they weaken to $8.8\times10^{-6}$ and
$8.0\times10^{-4}$. The existing one-fluid
reconstruction is compatible in pointwise 95\% bands with the
$\Lambda$CDM reference functions.

The comparison shows that galaxy velocities and survey scales are
central to the inferred pressure bounds. At the pressureless limits,
the scalar can already fail to cluster on the smallest measured
scales. This suggests qualitatively that requiring scalar clustering
on those scales would impose a stronger restriction than the
velocity-data bounds; we have not quantified that additional constraint.
Measurements resolving the scale dependence of growth, together with
lensing of the common gravitational potential, could test this distinction.

\begin{acknowledgments}
This article is based upon work from COST Action CA21136, Addressing
observational tensions in cosmology with systematics and fundamental
physics (CosmoVerse), supported by COST (European Cooperation in
Science and Technology).
\end{acknowledgments}

\section*{Data availability}
The likelihood inputs, their sources, scripts, stored posterior
samples and fit outputs are available in the public
repository~\cite{UDMrepository}. The Supplemental Material~\cite{UDMsupplement}, which includes
Refs.~\cite{Li2026Compilation,Turner2025,Lai2025,Percival2004,SciPy2020,Cowan2011,Lewis2000,DESIDR1Products},
gives the growth sample and covariances, detailed sensitivity tests,
and the numerical procedures and validation underlying the reported
results.

\section*{Declaration of generative AI and AI-assisted technologies in the manuscript preparation process}
During the preparation of this work the authors used Claude (Anthropic)
and Codex (OpenAI) to assist in drafting and editing parts of the text
and in writing and checking the analysis and plotting code. The
scientific content, the analysis choices and the final wording were
determined by the authors, who reviewed and edited all material and take
full responsibility for the content of the published article.

\appendix
\section{Linear perturbation equations}
\label{app:equations}

For a single scalar without anisotropic stress, the Newtonian
potential $\Phi$ obeys the master equation
\cite{Bertacca2010}
\begin{equation}
 \begin{aligned}
 &U_{,\eta\eta}
 +\left(\cs^2k^2-\frac{\theta_{,\eta\eta}}{\theta}\right)U=0,\\
 &U=\frac{2\Phi}{\sqrt{\rho_\phi+p_\phi}},\qquad
 \theta=\frac1{\sqrt3\,a\sqrt{1+w_\phi}},
 \end{aligned}
 \label{eq:master}
\end{equation}
where $\eta$ is conformal time. For $k\neq0$ the Einstein constraints
give $-k^2\Phi=a^2\delta\rho_{\phi,\mathrm{com}}/2$.
Substitution of the definition of $D$, with
$Q=\cs^2k^2/(aH)^2$, yields
\begin{equation}
 \begin{aligned}
 &D_{,NN}+(1-q+\beta)D_{,N}\\
 &\quad+[Q-(1+q)+\beta_{,N}+(1-q)\beta]D=0 .
 \end{aligned}
 \label{eq:D-second}
\end{equation}
Energy-momentum conservation gives
$v=D_{,N}+\beta D=-\vartheta/(aH)$. Differentiating this relation
and using Eq.~\eqref{eq:D-second} cancels the pressure-derivative
terms, leaving $v_{,N}=-(1-q)v+(1+q-Q)D$.
Together with $y_{,N}=3w_\phi y+(1+w_\phi)v$ and
$1+q=3(1+w_\phi)/2$, this proves Eq.~\eqref{eq:growth}.
For constant pressure and $\cs=0$ it reduces to the usual
pressureless-matter growth equation.

\bibliography{refs}
\end{document}